\documentclass[3p,12pt]{elsarticle}
\makeatletter\usepackage[T1]{fontenc}
\usepackage[utf8]{inputenc}
\usepackage{graphicx}
\usepackage{booktabs}
\usepackage{amsmath}
\usepackage{tikz}
\@ifpackageloaded{amssymb}{}{\usepackage{amssymb}}
\usepackage{xcolor}
\@ifpackageloaded{natbib}{}{\usepackage[authoryear]{natbib}}
\@ifpackageloaded{hyperref}{}{\usepackage[hidelinks]{hyperref}}

\newcommand{\nMunicipalities}{twelve}
\newcommand{\popTotal}{4{,}433{,}976}
\newcommand{\hhTotal}{2{,}051{,}901}

\newcommand{\nSources}{thirty-seven}
\newcommand{\nAVQvars}{twenty-three}

\newcommand{\spineCells}{2{,}821}
\newcommand{\spineDiscrepant}{zero}
\newcommand{\spineMunicipalities}{fifteen}

\newcommand{\maeSectionMin}{0.72}
\newcommand{\maeSectionMax}{1.57}
\newcommand{\maeMultinomial}{9.6}

\newcommand{\pfExactSections}{994}
\newcommand{\pfTotalSections}{2{,}118}

\newcommand{\coordMedianDispl}{87}
\newcommand{\coordWithinSection}{100\%}

\newcommand{\mreAlphaPos}{$4\times10^{-4}$}
\newcommand{\stateSpaceKNC}{161{,}280}

\newcommand{\convivenzaMin}{1.1}
\newcommand{\convivenzaMax}{2.3}

\newcommand{\scarpaMunicipalities}{330}

\newcommand{\pfDistribMaxDev}{0.8}

\newcommand{\diamondPairsKNC}{67}
\newcommand{\pairsKNC}{333}
\newcommand{\diamondPairsKSC}{26}
\newcommand{\pairsKSC}{96}

\newcommand{\fitTol}{$10^{-8}$}
\newcommand{\stateSpaceKtenC}{$3.7\times10^{7}$}
\newcommand{\stateSpaceMilanoNIL}{$1.4\times10^{7}$}

\newcommand{\poolER}{4{,}629}
\newcommand{\poolLomb}{8{,}111}
\newcommand{\donorReuseMin}{24.5}
\newcommand{\donorReuseMax}{84.3}
\newcommand{\donorCoverageMin}{99.7}
\newcommand{\avqCoverageGap}{2}

\newcommand{\bsRegisterForeign}{40{,}090}
\newcommand{\bsCensusForeign}{37{,}478}
\newcommand{\ipfIterMin}{9}
\newcommand{\ipfIterMax}{88}
\newcommand{\ipfResidual}{$10^{-11}$}
\newcommand{\tierZeroTVD}{0.0023}
\newcommand{\tierZeroTVDzone}{0.029}
\newcommand{\geoTVDmin}{0.156}
\newcommand{\geoTVDmax}{0.197}
\newcommand{\excessBrescia}{2.08}

\newcommand{\excessBologna}{2.57}
\newcommand{\excessSectionParma}{1.29}
\newcommand{\excessSectionNull}{1.01}
\newcommand{\bolognaCountries}{155}
\newcommand{\bresciaResidual}{10.8}
\newcommand{\parmaSections}{1{,}320}

\newcommand{\addrFromSection}{99.6}
\newcommand{\sectionMeanMin}{66}
\newcommand{\sectionMeanMax}{175}
\newcommand{\refYear}{1 January 2024}

 \newcommand{\nRegionMunicipalities}{330}

\newcommand{\nYearsSeries}{seven}

\newcommand{\workstation}{a 12-core AMD Ryzen AI~9 HX~375 with 64\,GB of
memory, running Linux under WSL2}

\newcommand{\nFleet}{254}

\newcommand{\fleetThreshold}{3\,000}
\newcommand{\fleetPopShare}{95.1\%}

\newcommand{\nArticulatedER}{11}

\newcommand{\pctArticulatedPop}{38.9\%}
\newcommand{\pctUnarticulatedPop}{61.1\%}
\newcommand{\hamletImbalance}{550$\times$}

\newcommand{\ipfOffsetMin}{0.10}
\newcommand{\ipfOffsetMax}{0.18}

\renewcommand{\nMunicipalities}{245}
\newcommand{\nMunicipalitiesER}{244}
\newcommand{\nReference}{twelve}
\renewcommand{\nFleet}{233}

\renewcommand{\popTotal}{4{,}433{,}976}

\newcommand{\coverageMunicipalities}{74}

\newcommand{\indPerStateBands}{1.30, 2.27, 4.21, 8.64, 20.1}
\newcommand{\excludedMunicipality}{Sarmato}
\newcommand{\excludedPop}{2{,}931}
\newcommand{\excludedRatio}{0.95}

\renewcommand{\mreAlphaPos}{$2$--$5\times10^{-4}$}
\newcommand{\fitResidualFleetMin}{$2.2\times10^{-4}$}
\newcommand{\fitResidualFleetMed}{$4.8\times10^{-4}$}
\newcommand{\fitResidualFleetMax}{$1.0\times10^{-3}$}

\newcommand{\exclusionMassAll}{zero}
\newcommand{\nExclusionsRef}{28--35}

\newcommand{\sampleMREmin}{3.95}
\newcommand{\sampleMREmax}{15.81}
\newcommand{\meanZmin}{0.78}
\newcommand{\meanZmax}{0.91}
\newcommand{\meanZtheory}{0.80}
\newcommand{\sdZmin}{0.98}
\newcommand{\sdZmax}{1.39}
\newcommand{\sdZcellsMin}{257}
\newcommand{\sdZcellsMax}{1{,}751}
\newcommand{\zThreeMin}{0.00}
\newcommand{\zThreeMax}{1.15}

\renewcommand{\maeSectionMin}{0.41}
\renewcommand{\maeSectionMax}{1.57}
\newcommand{\maeSectionRelMin}{0.26}
\newcommand{\maeSectionRelMed}{0.68}
\newcommand{\maeSectionRelMax}{2.11}
\renewcommand{\sectionMeanMin}{30}
\renewcommand{\sectionMeanMax}{309}
\newcommand{\corrSectionMin}{0.9994}

\renewcommand{\donorReuseMin}{1.4}
\renewcommand{\donorReuseMax}{84.3}

\newcommand{\blockMunicipality}{Cesena}
\newcommand{\blockZones}{12}
\newcommand{\blockCount}{16}
\newcommand{\blockFinest}{384}

\newcommand{\releaseTag}{release-v2.0}
\newcommand{\zThreeAtt}{0.3}
\newcommand{\corrStrMin}{0.986}

\newcommand{\carpiPop}{72{,}523}
\newcommand{\faenzaPop}{58{,}843}
\newcommand{\lugoPop}{32{,}225}

\newcommand{\doiDataset}{10.5281/zenodo.22647404}
\newcommand{\doiConcept}{10.5281/zenodo.22647403}
\newcommand{\doiViewer}{10.5281/zenodo.22646253}
\newcommand{\doiPipeline}{10.5281/zenodo.22646242}
\newcommand{\arxivReport}{arXiv:2608.27111}
\makeatother
\begin{document}
\begin{frontmatter}
\title{Animarium: an open, reproducible pipeline for synthetic populations
of Italian cities --- from ISTAT sources to open data}

\author[difa]{Mirko Degli Esposti\corref{cor1}}
\ead{mirko.degliesposti@unibo.it}
\cortext[cor1]{Corresponding author.}
\affiliation[difa]{organization={Department of Physics and Astronomy (DIFA),
University of Bologna}, city={Bologna}, country={Italy}}

\begin{abstract}

Local public decisions --- siting a service, targeting a campaign,
assessing who is exposed to a hazard --- are taken at a geography that
official statistics do not describe: rich aggregates are published for
small areas, rich variables for large ones, never both at once. Spatial
microsimulation bridges the gap by reweighting a survey sample against
administrative benchmarks, an approach bounded by the sample's support,
its access conditions and the municipal level of the benchmarks. We
present \emph{Animarium}, an openly released system that takes the
complementary, sample-free route. Synthetic populations are generated
from published aggregates alone --- census and register tables,
census-section counts, the national address register, public-use survey
microdata and municipal open data, every source certified in a registry
with licence, fingerprint and declared limits of use. A maximum-entropy
joint model gives each demographic attribute a declared place; survey
respondents donate whole attitudinal vectors; the country of citizenship
of foreign residents is conditioned at whatever sub-municipal resolution
a municipality publishes, on a declared four-level scale; individuals are
placed to census section, year of age and address; households satisfy the
census size distribution section by section. The release covers
\nMunicipalitiesER{} of the \nRegionMunicipalities{} municipalities of
one Italian region --- \fleetPopShare{} of its residents --- plus one
city of a neighbouring region: \popTotal{} individuals in \hhTotal{}
households at the reference date of \refYear{}. 
Populations at this resolution are also the missing inhabitants of the
geometric and physical city models now assembled as urban digital twins,
which represent the built environment but not the people in it.
It is reproducible byte
for byte from a tagged commit, released under a privacy-by-construction
public regime, and browsable in a dependency-free viewer where every
number carries its comparison and every view is a citable URL.
\end{abstract}

\begin{keyword}
synthetic population \sep spatial microsimulation \sep maximum entropy
\sep open data \sep census \sep reproducibility
\end{keyword}

\end{frontmatter}

\section{Introduction}\label{sec:intro}

Local public decisions are taken at a geography that official statistics
do not describe. Where to site a service, whom a communication campaign
will reach, which streets a remediation plan should address, who is
exposed to a contaminated site: each of these questions is about a joint
distribution --- who lives where, with whom, in what condition --- at a
scale well below the level at which counts are published. The finer the
decision, the coarser the available evidence. Statistical offices
publish rich aggregates for small areas and rich variables for large
ones, but never both at once, and the analyst who needs individuals is
left to reconstruct them.

Simulation makes the same demand more sharply. Agent-based models, and
more recently simulations whose agents are driven by large language
models, begin by instantiating a population of individuals, and are only
as credible as that population is. An agent needs a place to be:
neighbourhood, exposure, proximity, the composition of the street and of
the household are properties that do not exist at all in a population
resolved at the municipality, however well its municipal margins are
reproduced. 
That place is increasingly being built. Considerable effort now goes
into geometric and physical models of cities --- building stock in several
dimensions, street networks, vegetation,buildings, thermal and hydrological behaviour, just to mention few
 --- assembled under the heading of urban digital twins \citep{batty2018}.
What these models consistently lack is their inhabitants: the concept
descends from the digital representation of physical assets, and the
social component of the city has remained underrepresented in it
\citep{russo2026}. A synthetic population resolved to the census section
and organised into households is, on this reading, the missing half ---
the residents such a model needs, at the scale and in the place where
its geometry already is.

A synthetic population is the standard answer to both
demands --- a set of simulated individuals whose collective statistics
match what is known --- and the question is how to build one, and at what
geography.

The dominant approach reweights a survey sample against administrative
totals, area by area \citep{tanton2014,hermes2012}; for Italy the state
of the art is the systematic comparison of \citet{scarpa2026}, on
precisely the region studied here. That route carries three structural
constraints, discussed in Section~\ref{sec:related}: its support is the
donor sample, its richest inputs are restricted microdata, and its
benchmarks stop at the municipality, the household layer being the first
casualty. This paper takes the complementary, sample-free route
\citep{lenormand2013}: individuals are drawn from an explicit joint
distribution --- the maximum-entropy distribution consistent with
published aggregate constraints --- which by construction is supported on
every combination the constraints allow, is exactly as diverse as the
constraints permit, and requires nothing that is not public.

On that basis we built, and here present, a complete system:
\emph{Animarium}, an openly released set of synthetic populations for
\nMunicipalities{} Italian municipalities --- every municipality of
Emilia-Romagna above \fleetThreshold{} inhabitants, \nMunicipalitiesER{}
of the region's \nRegionMunicipalities{} and \fleetPopShare{} of its
residents, plus Brescia in Lombardy  --- for a total of
\popTotal{} individuals in \hhTotal{} households at the reference date
of \refYear{}, generated from published aggregates alone and released
together with the pipeline that produced them and a viewer through
which they can be examined. \nReference{} of them carry a sub-municipal
articulation and are documented case by case in this paper: the
region's provincial capitals, two smaller municipalities, and the city
outside the region. The remaining \nFleet{} have no articulation below
the census section; the same pipeline ran unchanged on all of them, and
Section~\ref{sec:measure} reports their diagnostics as a distribution.
 The design
target throughout is a population fine-grained enough to be
\emph{instantiated} rather than merely tabulated: each individual
occupies a census section of a few dozen to a few hundred residents, at
a street address, in a household whose size the census fixes section by
section. Each attribute, moreover, carries the resolution of the source
that determined it, from national survey structure down to the section
itself where a municipality's open data allow --- a graded scheme that
Section~\ref{sec:rings} develops on the country of citizenship of
foreign residents, and that is declared rather than hidden.
The contribution is the system as a whole, and it rests on five
properties that we state here and substantiate in the body of the paper.

\begin{enumerate}
\item \emph{Public sources only, to census-section geography.} Every
input is a published source, and the output resolves to the census
section, with households constrained by the census size distribution in
every section and, where municipal open data permit, individual
attributes conditioned at sub-municipal resolution
(Sections~\ref{sec:sources} and~\ref{sec:rings}).
\item \emph{Certified provenance.} All \nSources{} sources are recorded
in a registry declaring, for each, its universe, licence, cryptographic
fingerprint and limits of use, verifiable by a single command
(Section~\ref{sec:sources}).
\item \emph{Reproducibility, and replication.} Regenerating the release
from the tagged commit reproduces every file identically; the seed is a declared
parameter, so the same command yields either that population or a
different draw from the same fitted distribution
(Section~\ref{sec:measure}).
\item \emph{Privacy by construction.} The populations are simulated from
aggregates, not anonymised from personal records: no released component
derives from an identifiable individual, and the public release regime
is enforced in the data themselves (Section~\ref{sec:real}).
\item \emph{A release, not only a method.} The populations are
downloadable as an open dataset and browsable in a dependency-free
viewer in which every number carries its comparison against the city and
against the census, and every view is a citable URL
(Section~\ref{sec:viewer}).
\end{enumerate}

Two boundaries define what this paper is not. It is not a methods paper:
the maximum-entropy solver, its convergence behaviour and its benchmarks
are the subject of a separate publication
\citep{degliesposti2026solver} and are used here as an instrument. And
although simulation is the motivation stated above, no agent-based or
language-model experiment is run or assessed here; what such simulations
validly show is a live question \citep{larooij2025} addressed by
companion work \citep{degliesposti2026sive}, and the persona rendering
the released records carry is described, in
Section~\ref{sec:outlook}, as an affordance rather than a result. The
full technical record of the system is available as a technical report
\citep{degliesposti2026report}. The paper proceeds by positioning the
work among existing approaches (Section~\ref{sec:related}), then
describing the sources and their certification
(Section~\ref{sec:sources}), the architecture
(Section~\ref{sec:rings}), what in a released record is actually real
(Section~\ref{sec:real}), the measurements at the release tag
(Section~\ref{sec:measure}), the viewer and release regimes
(Section~\ref{sec:viewer}), and what the release enables next
(Section~\ref{sec:outlook}).
\section{Related work}\label{sec:related}

Methods for synthetic population generation divide on a question that is
easy to state and consequential in practice: does the method require a
sample of individual records? Reviews organise the field in various ways
\citep{hermes2012,tanton2014,chapuis2022}, but this is the distinction
that governs what can be built, where, and by whom. The sample-based
side --- reweighting and, more recently, deep generative modelling ---
learns from microdata; the sample-free side generates from published
aggregates alone. This work sits on the second side, and takes from the
first both its evaluation practice and its cautionary lessons.

The reweighting family calibrates a survey sample to small-area totals,
deterministically by iterative proportional fitting \citep{deming1940}
or generalised regression \citep{deville1992}, or probabilistically by
combinatorial optimisation, which selects integer copies of respondents
directly \citep{williamson1998}; the trade-offs are mapped by the
reviews \citep{hermes2012,tanton2014} and embodied in mature software
\citep{templ2017}. \citet{scarpa2026} give the sharpest recent instance,
and the closest work to ours in territory and intent: reweighting
EU-SILC to all \scarpaMunicipalities{} municipalities of
Emilia-Romagna, validated externally against fiscal records --- an
exercise that exposes how strongly the result depends on which
benchmarks carry the target variable. Their distributional validation
is of particular interest here: in large cities, where calibrated
weights are large, the synthetic age distribution shows spurious peaks,
each a heavily weighted respondent replicated many times over. The
artefact is the visible face of a structural property of the route ---
the effective diversity of a reweighted population can be a small
fraction of its nominal size, an effect that grows with the number of
constraints and can be quantified as an effective sample size,
collapsing from thousands to tens of donors as constraints accumulate
\citep{degliesposti2026solver}. It is not a defect of execution: it is
what replicating a fixed pool under tightening margins must do.

A newer branch of the same side replaces reweighting with learning.
Variational autoencoders were introduced to population synthesis to
generate individuals by decoding samples from a learned latent space,
recovering attribute combinations that a finite sample never contains
\citep{borysov2019}; normalising flows and, more recently, diffusion
models extend the idea to the multimodal categorical distributions that
realistic attribute sets produce \citep{kim2023,tang2025}. On the
diversity problem that reweighting cannot escape, these methods are a
genuine advance: they generate rather than replicate. But they learn
from individual-level records, and inherit the other two constraints
unchanged. Where the microdata are restricted --- as the richest
Italian survey files are --- whoever holds the aggregates cannot apply
the method, nor redistribute its output under the licence of the
published tables; and a sample carrying no sub-municipal identifier
cannot teach a model to place anyone in a census section. The
requirement is definitional rather than incidental: a model that learns
a distribution over individuals needs individuals to learn from.

The second family dispenses with the sample. Synthetic reconstruction
builds the population from published tables directly, and the
sample-free route has been compared with the sample-based one at least
since \citet{lenormand2013}, who found it competitive at the household
level precisely where sparse samples fail. Its principled form is
maximum entropy: among all joint distributions consistent with the
published constraints, take the one that assumes nothing else, and draw
the population from it. What has historically confined this route to
small attribute spaces is the cost of fitting; persistent contrastive
divergence removes that barrier at the state-space sizes real
municipalities require, with accuracy on constrained margins matching
exact solvers and diversity measurably at the maximum the constraints
permit \citep{degliesposti2026solver}. The present paper is not that
methods contribution: it is the system built on it --- sources,
architecture, households, geography, release --- and its subject is
everything the solver does not decide. 

A distinct, recent strand publishes openly released national synthetic
populations as contributions in their own right: Canada
\citep{predhumeau2023}; the United States, both a national
individual-and-household dataset \citep{rineer2025} and a geographically
explicit population with social networks \citep{jiang2024}; Ireland,
with four generation methods compared at electoral-division level
\citep{caulfieldcurley2025}. These releases share open inputs and a
documented generation procedure. Relative to this genre, the release
described here differs on four points that the rest of the paper
substantiates: geography to the census section, with households
constrained by the census size distribution in every section; a source
registry that makes provenance checkable rather than narrated; byte-level
reproducibility of the entire release from a tagged commit; and an
inspection instrument --- none of the cited releases ships a viewer, and
we regard the ability of any reader to confront every number with its
census counterpart as part of the release, not an accessory to it.

Italy is absent from this genre, and not for want of raw material: its
statistical office publishes sub-municipal aggregates of unusual
richness \citep{istat2026nota}.

Two Italian efforts bound the gap from either side. The FOSSR
research-infrastructure cluster, funded under the national recovery
plan, offers among its services a Synthetic Populations Generator
addressed --- in terms close to our own --- to research settings in
which population microdata are unavailable and information exists only
in aggregate form; its code and interface are announced for release
through the cluster's virtual research environment \citep{fossr2026}.
It is a generator offered as a service, and a welcome one; it is not a
released population. At the other end, \citet{garrone2026} builds a
synthetic population of a 746-inhabitant mountain municipality, with
residents placed on road-network nodes, to drive an agent-based model
of care accessibility: Italian applications are already asking for
located synthetic individuals, and currently build them per study, with
the resulting data available on request rather than released. What is
missing between the two is what this paper contributes: populations
that are generated, measured, documented and published, so that the
next study begins from a dataset rather than from a pipeline.

Finally, a fast-growing literature drives synthetic populations with
large-language-model agents, and a critical strand asks what such
simulations validly show \citep{larooij2025}. That demand is one reason
statistically controlled, well-documented populations matter --- a freely
generated persona set risks collapsing toward an average individual,
which is again a diversity failure --- but the question of validating
LLM-driven use is deliberately outside this paper: the released records
include a narrative rendering that makes them usable as personas, and
companion work develops the measurement protocol that such use requires
\citep{degliesposti2026sive}.

\section{Sources and their certification}\label{sec:sources}

Every municipality receives its data through three doors, at three
granularities. The first is the statistical office's dissemination API,
which serves census and register tables at the level of the municipality
as a whole; these tables measure structure rather than size --- a
metropolis of 1.4 million and a town of 49 thousand produce the same
grid of rows, with only the counts changing. The second is the
territorial bases: one workbook per region, one row per census section,
carrying population by age and sex, citizenship, education, employment,
migratory background and household sizes --- the door through which the
sub-municipal geography of Sections~\ref{sec:rings}
and~\ref{sec:measure} enters. The third is municipal open data ---
chiefly citizenship by country at sub-municipal level --- and it is the
only optional door: the pipeline is designed to degrade gracefully when
a municipality publishes nothing, falling back to what the census margin
alone supports, so that the absence of a local source changes the
resolution of one attribute, never the feasibility of the population.

What turns this collection of downloads into a method is the registry.
All \nSources{} external sources are recorded in a single file that
declares, for each: its \emph{universe} (what population, at what date,
under which definitions the numbers count), its licence, its access
date, a cryptographic fingerprint of the raw files, and its declared
limits of use --- what the source can and cannot support. The registry
is executable rather than narrative: one command re-verifies every
fingerprint and every declared count against the files on disk.
Sources used only for validation are registered and fingerprinted like
the others, but never redistributed.

The universe of a source includes its date, and dates are the one
dimension on which the sources cannot be reconciled. A released
population is an \emph{instant}: its spine is the population register
at 1~January, its conditional structure the census of the preceding
31~December, its attitudinal layer a survey pool of the two preceding
years, its section geometry an earlier census round. Combined as levels
these vintages would be incoherent; combined as conditional form over a
single dated spine (Section~\ref{sec:rings}), the reference instant of
the population is exactly that of its spine, and every other vintage is
recorded in the registry rather than absorbed. The reference year is a 
parameter of the generation, not an assumption
compiled into it, and the acquisition is already plural: each source
table is downloaded as a series of \nYearsSeries{} annual instants, so
the alternative reference dates are on disk rather than one request
away. What bounds the choice is that the tables do not share the same
coverage --- some are published for a single year --- so the feasible
instants are their intersection, narrower than any one series, and
narrower still across a change of section geometry between census
rounds. 

Table~\ref{tab:sources} summarises the source families and their legal
condition.

\begin{table*}[t]
\centering
\caption{Source families, providers, licences and legal condition. All
sources are recorded individually in the registry, with universe,
access date, fingerprint and declared limits of use.}
\label{tab:sources}
\small
\begin{tabular}{@{}p{0.34\textwidth}p{0.17\textwidth}p{0.11\textwidth}p{0.24\textwidth}@{}}
\toprule
family & provider & licence & condition \\
\midrule
census and register tables (SDMX API) & ISTAT & CC-BY-4.0 & open,
declared \\
territorial bases: census-section counts & ISTAT & CC-BY-4.0 & open
(site-wide licence) \\
national address register (ANNCSU) & ISTAT and Revenue Agency &
CC-BY-4.0 & open data under Reg.\ (EU) 2023/138 \\
public-use survey microdata (AVQ) & ISTAT & CC-BY-4.0 & public-use
file \\
municipal data: citizenship by country, first names, surnames & six
municipalities & CC-BY-4.0 & municipal open-data portals \\
2011 census: detailed qualifications, economic activity & ISTAT &
CC-BY-4.0 & open, bulk download \\
CLAIST classification of qualifications & ISTAT & CC-BY-4.0 & open
(site-wide licence) \\
onomastic repertoires by country & Wikipedia, Wiktionary, CC0
collections & CC-BY-SA / CC0 & open, provenance declared \\
\bottomrule
\end{tabular}
\end{table*}

Two entries carry the legal weight of the release. The address register
is a European \emph{high-value dataset}, released in open form under
the Open Data Directive with the prior favourable opinion of the
Italian data protection authority: the one source that ties synthetic
individuals to real addresses has been vetted at that level --- and
Section~\ref{sec:real} withholds the address anyway. The survey
microdata are \emph{public-use files}, whose disclosure protection is
applied at source and inherited here. The attribution file shipped with
the data is generated from the registry, so that it cannot drift from
the sources actually used.

\section{Architecture: the four rings}\label{sec:rings}

The architecture answers one question for every attribute of every
record: \emph{where does this value come from, and what constrains it?}
The answer is organised in four rings (Figure~\ref{fig:rings}).
Ring~1 draws the joint demographic core from a maximum-entropy model
under census constraints. Ring~2 attaches the attributes that no census
table can constrain: attitudes and health, donated as whole survey
response vectors, and the country of citizenship of foreign residents,
whose geographic structure comes --- where a municipality publishes it
--- from municipal open data. Ring~3 places each individual in a census
section, a year of age and an address. Ring~4 assembles households under
the census size distribution of each section.

The rings are strata of conditioning rather than phases of a program:
each conditions only on what the rings above it have fixed, so that the
provenance table of Section~\ref{sec:real} can be read off the
architecture --- every component of a record belongs to exactly one
ring and inherits that ring's guarantees. Execution follows the strata
in the ordinary case and departs from them in one: where a municipal
source resolves the country of citizenship below the zone of ring~1, its
conditioning geography is the census section, and the attribute is
therefore finalised together with placement. The stratum is unchanged;
only the order of computation is.

What the four rings have in common is the discipline announced in
Section~\ref{sec:intro}: an attribute is attached at the resolution of
the source that determines it, and that resolution is declared rather
than levelled. A single record therefore carries several resolutions at
once, and knowing which is which is what makes it usable --- it is the
difference between a population that reproduces municipal margins and
one in which a neighbourhood has a composition. Everything downstream
of the four rings --- detailed qualification titles, economic sector and
position, names, biographies --- is a declared deterministic derivation:
it adds the legibility that makes a record usable as a persona, and no
information, which is why the public release regime can drop it without
analytic loss (Section~\ref{sec:real}).

 \ifdefined\TWOCOL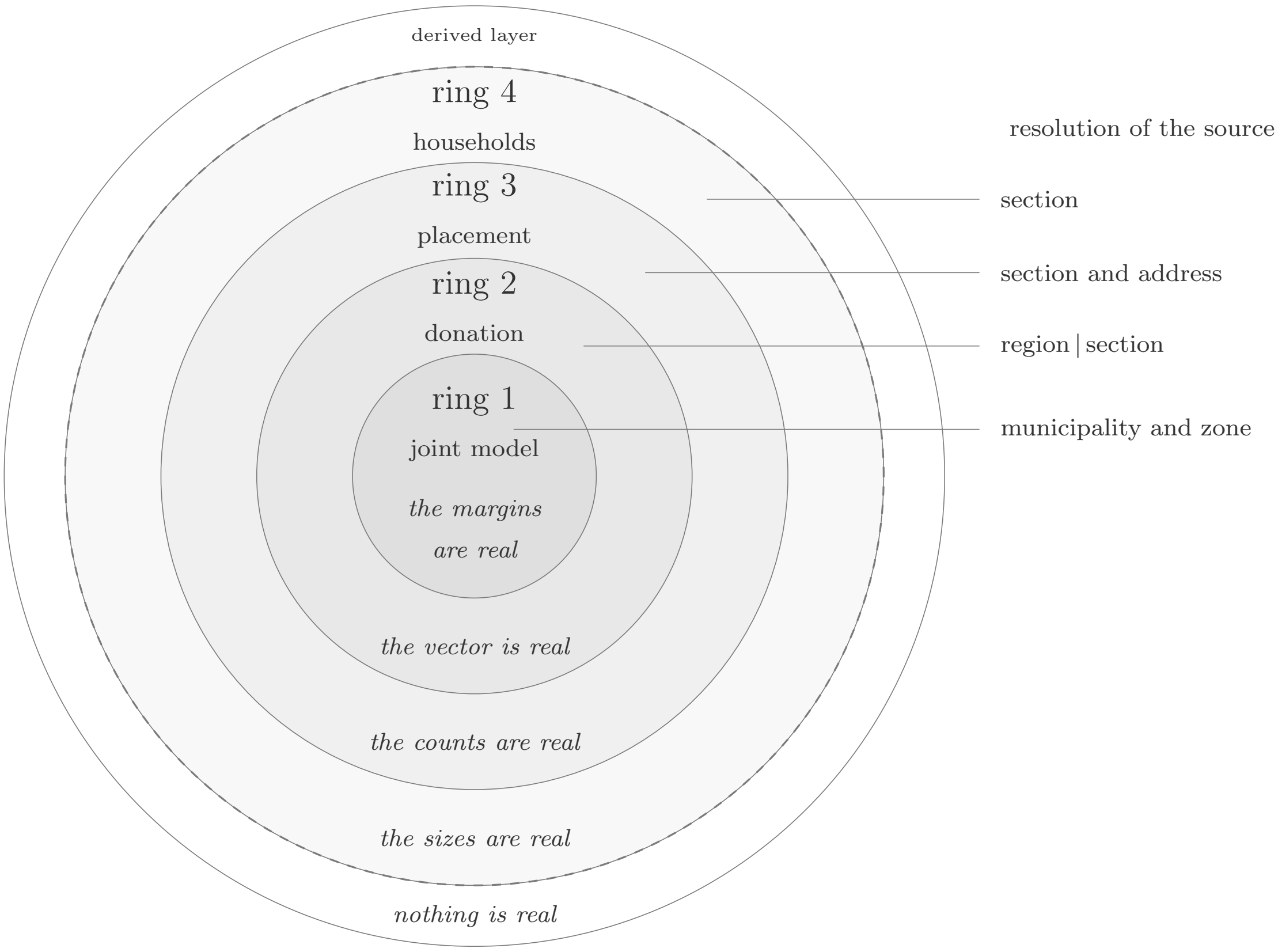
\begin{figure*}[t]\else\begin{figure}[!ht]\fi
\centering
\begin{tikzpicture}[lbl/.style={align=center, inner sep=0pt}]
\definecolor{ringone}{HTML}{DFDFDF}
\definecolor{ringtwo}{HTML}{E8E8E8}
\definecolor{ringthree}{HTML}{F0F0F0}
\definecolor{ringfour}{HTML}{F8F8F8}
\definecolor{ringder}{HTML}{FFFFFF}
\definecolor{edge}{HTML}{7A7A7A}
\definecolor{ink}{HTML}{333333}
\foreach \r/\c in {54/ringder, 47/ringfour, 36/ringthree, 25/ringtwo, 14/ringone}
  \filldraw[fill=\c, draw=edge, line width=0.3pt] (0,0) circle (\r mm);
\draw[draw=edge, dashed, line width=0.6pt] (0,0) circle (47mm);
\node[lbl,text=ink] at (0,6mm)    {\small ring 1\\[1pt]\scriptsize joint model};
\node[lbl,text=ink] at (0,19.5mm) {\small ring 2\\[1pt]\scriptsize donation};
\node[lbl,text=ink] at (0,30.5mm) {\small ring 3\\[1pt]\scriptsize placement};
\node[lbl,text=ink] at (0,41.5mm) {\small ring 4\\[1pt]\scriptsize households};
\node[lbl,text=ink] at (0,50.5mm) {\tiny derived layer};
\node[lbl,text=ink] at (0,-6mm)    {\scriptsize\itshape the margins\\[-1pt]\scriptsize\itshape are real};
\node[lbl,text=ink] at (0,-19.5mm) {\scriptsize\itshape the vector is real};
\node[lbl,text=ink] at (0,-30.5mm) {\scriptsize\itshape the counts are real};
\node[lbl,text=ink] at (0,-41.5mm) {\scriptsize\itshape the sizes are real};
\node[lbl,text=ink] at (0,-50.5mm) {\scriptsize\itshape nothing is real};
\begin{scope}[font=\scriptsize, text=ink]
 \node[anchor=west, font=\scriptsize] at (60mm,40mm) {resolution of the source};
 \foreach \m/\t in {7/{municipality and zone},
                    19.5/{region\,\textbar\,section},
                    30.5/{section and address},
                    41.5/{section}} {
   \draw[edge, line width=0.3pt]
     ({\m*0.643 mm},{\m*0.766 mm}) -- (58mm,{\m*0.766 mm});
   \node[anchor=west] at (59mm,{\m*0.766 mm}) {\t};
 }
\end{scope}
\end{tikzpicture}
\caption{The four rings. Each conditions only on what the rings inside it
have fixed, which is why the provenance of a released record can be read
off the architecture: the upper half of each band names the ring, the
lower half states what, of the attributes it adds, is real
(Section~\ref{sec:real}), and the right-hand column gives the resolution
of the source that determines them. Ring~1 draws the demographic core
from a maximum-entropy model whose levels come from the population
register and whose form from the census; ring~2 donates whole survey
response vectors and, for foreign residents, the country of citizenship
at whatever sub-municipal resolution a municipality publishes; ring~3
places each individual in a census section, a year of age and an address;
ring~4 assembles households under the census size distribution of each
section. Outside the dashed boundary, the derived layer --- detailed
titles, sector, names, biographies --- is a deterministic function of what
the rings have already generated and adds no information. The shading
fades outward with how much of each layer is real.}
\label{fig:rings}
\ifdefined\TWOCOL\end{figure*}\else\end{figure}\fi

\subsection{Ring 1: the maximum-entropy demographic core}
 
Ring~1 models the joint distribution of up to nine categorical
attributes --- sex, age class, marital status, citizenship class,
education, professional condition, migratory background, parents'
origin, and sub-municipal zone --- as the maximum-entropy distribution
consistent with a structured set of constraints. Two design decisions
give the constraint set its shape.
 
The first is the \emph{spine}. Among the available sources, exactly one
is treated as hard: the register counts of population by sex, age class
and marital status, which define the accounting identity of the
municipality --- how many people, of which kind, the totals must honour
to the unit. Every other source enters \emph{soft}, and enters as
\emph{form rather than level}: a census or local table contributes the
conditional structure it observes --- how education distributes within
an age--sex group, how a zone's composition deviates from the city's ---
rescaled so that its margins agree with the spine. Sources of different
universes and reference dates therefore never fight over totals; they
contribute shape, and the spine contributes level.
 
The asymmetry is less arbitrary than it looks, and the reason is worth
stating where the objection arises. Register and census are not
independent sources: under the permanent census both are dissemination
products of the same underlying register of individuals
\citep{istat2026nota}, so rescaling the census layer onto the spine is,
on the spine's own margins, close to the identity --- a claim measured,
and found exact to the unit, in Section~\ref{sec:measure}. What the rule
buys is therefore not a correction but a guarantee: the totals of the
population are those of one dated, hard source, and no combination of
soft tables can move them.
 
The same rule resolves the geography. For municipalities with a
sub-municipal articulation, the zone coordinate is constrained by
section-derived tables --- population by age and sex, citizenship,
education, employment, migratory background, aggregated from census
sections to zones --- each entering as the conditional share of a zone
within a demographic group, with the group's total closed on the spine.
Within ring~1, then, one principle covers both the socio-economic
attributes and the geography: everything but the spine is conditioned
form. Ring~2 applies the same rule to the country of citizenship, at
whatever resolution a municipality's open data support.

Table~\ref{tab:constraints} lists the blocks of the constraint set and,
for each, where its form and its levels come from. The table makes
visible what the prose above states once: no source ever contributes
its own levels, except the register. The mechanism is three lines of
code --- a conditional share read from the census, multiplied by the
register count of the group it conditions on --- applied at three
scales: register to census for the municipal blocks, municipality to
age class for the blocks the census publishes only by class, and
municipality to zone for the territorial blocks, where the same share
is read from census sections aggregated to the zone and the register
count of the group closes the total. The territorial blocks are built
in a fixed order: the first, population by zone, sex and age, becomes
the row margin that every subsequent block must honour, so that a
zone's citizenship, education and employment profiles are all
consistent with one and the same zone population. The hard/soft
asymmetry has, moreover, a reason that is measured rather than argued:
the register table is the only source in the whole dissemination that
articulates marital status --- the census declares the dimension in its
data structure and collapses it to a single modality in every table
it publishes --- so for one axis of the spine there is no alternative
to treat as soft.
 
\begin{table*}[t]
\centering
\caption{The constraint set of ring~1: municipal blocks C1--C10 and
territorial blocks Z1--Z4. ``Form'' is the conditional structure a
block contributes; ``levels'' is the total it is rescaled to. Only C1
contributes levels. C5 and C6 enter as raw census shares and are
rescaled in the solver; C9 and C10 read the employed by sex from the
block C4 already built. Z1 is the spatial spine: it is built first and
becomes the row margin of Z2--Z4. Zone blocks exist only for
articulated municipalities.}
\label{tab:constraints}
\footnotesize
\setlength{\tabcolsep}{4pt}
\begin{tabular}{@{}p{0.07\textwidth}p{0.40\textwidth}p{0.15\textwidth}p{0.30\textwidth}@{}}
\toprule
block & content & form from & levels from \\
\midrule
C1 & sex $\times$ single-year age $\times$ marital status & --- &
     \textbf{register, exact counts} \\
C2 & sex $\times$ single-year age $\times$ citizenship & census &
     register, by sex and single-year age \\
C3, C4 & sex $\times$ age class $\times$ education / condition &
     census & register, by sex and age class \\
C5, C6 & education / condition $\times$ citizenship & census &
     none (rescaled in the solver) \\
C7, C8 & sex $\times$ migratory background; background $\times$
     parents' origin & census & citizenship margins of C2 \\
C9, C10 & sex $\times$ professional position / sector & census 2021 &
     employed by sex, from C4 \\
\midrule
Z1 & zone $\times$ sex $\times$ five-year age & census sections &
     register, single-year age \\
Z2 & zone $\times$ sex $\times$ macro-age $\times$ citizenship &
     census sections & block C2 \\
Z3 & zone $\times$ sex $\times$ education & census sections & block C3 \\
Z4 & zone $\times$ sex $\times$ employed & census sections & block C4
     (capped on Z1) \\
\bottomrule
\end{tabular}
\end{table*}
 
Two facts about the territorial blocks belong here because they bound
what the fleet can do. The first is coverage, and it is the sharpest
limit of the release: the statistical office publishes a sub-municipal
articulation for \nArticulatedER{} of the region's
\nRegionMunicipalities{} municipalities --- \pctArticulatedPop{} of its
population, and none of the remaining \pctUnarticulatedPop{} --- so the
zone coordinate exists only where the office has drawn it. Extending
the fleet to the whole region therefore extends the population but not
the spatial resolution above the section: \nReference{} municipalities
of \nMunicipalities{} carry a zone layer, and for the rest the census
section is both the finest and the only sub-municipal unit. What the
release gains in coverage it does not gain in articulation, and the two
should not be read as one.
Three further municipalities --- Carpi, Faenza and Lugo, of
\carpiPop{}, \faenzaPop{} and \lugoPop{} inhabitants --- do carry a
published articulation that the release does not use. Their partitions
are of the centre-and-hamlets kind, one urban core and a ring of
villages, with zone populations spanning up to \hamletImbalance{}
between the largest and the smallest; Carpi has a zone of fourteen
residents, which crossed with sex and sixteen age classes holds no one.
The pipeline flags the choice rather than making it silently.
The second is consistency between the two branches: when the municipal
tables and the census sections refer to the same census year, the
harmonisation of the territorial blocks against the municipal ones is
exactly the identity --- the initial shares already satisfy both
margins, and the fit moves nothing, to machine precision, in every
articulated municipality --- while a one-year offset between the two
branches costs \ipfOffsetMin--\ipfOffsetMax\% of the mass
(Section~\ref{sec:measure}). The full construction, block by block, is
documented in the technical report \citep{degliesposti2026report} and
readable in the released code.
 
The second decision is to declare what is observed and what is
extrapolated. The published tables constrain some interactions directly
(education by age and sex, for instance) and are silent on others; the
maximum-entropy solution fills the silent interactions with the least
committed joint consistent with what is constrained. This is a feature
to be stated, not hidden: which pairwise structure is census-backed and
which is model extrapolation is a property of the constraint template,
recorded with the release, and surfaced to the reader of the viewer
(Section~\ref{sec:viewer}). Impossible combinations that the sources do
not rule out explicitly --- an eight-year-old with a doctorate --- are
excluded by structural zeros declared in the constraint set.
 
The resulting model is a discrete exponential family over a state space
of \stateSpaceKNC{} demographic states per zone --- of the order of a
million states for an articulated municipality. At that size the space
is enumerable, and the model is fitted \emph{exactly}: the dual is
solved with exact gradients to a tolerance of \fitTol, and $N$
individuals --- $N$ the census population of the municipality --- are
then drawn independently from the fitted distribution. The consequence
matters for how Section~\ref{sec:measure} should be read: the mean
relative error of order \mreAlphaPos{} on constrained cells is sampling
noise, not fit error, which is why it does not grow with the size of
the state space across the order of magnitude the \nMunicipalities{}
municipalities span.
 
Exactness is a property of the present configuration rather than of the
method. The same model form admits a scalable fit by persistent
contrastive divergence, shown on synthetic benchmarks to preserve
accuracy and pool diversity as the attribute space grows well past
enumeration \citep{degliesposti2026solver}; the implementation used
here carries that solver as an alternative branch and compares the two
by Kullback--Leibler divergence wherever both can be computed. This
release does not need it. The configurations immediately beyond it do:
a ten-attribute set on one municipality of the fleet reaches
\stateSpaceKtenC{} states, and the finest available articulation of the
largest Italian city \stateSpaceMilanoNIL{} --- and it is at that
boundary, not at the present one, that the choice of solver becomes a
question.

\subsection{Ring 2: attributes at the resolution of their own source}

Ring~1 constrains what the census publishes at the level of the
municipality and its zones. Ring~2 attaches what it does not, and its
two contents are chosen by one criterion: their sources live at a
resolution other than the constraint set's. The asymmetries run in
opposite directions. Attitudes, health and institutional trust exist
only in a national survey, which supports conditioning no finer than the
region --- coarser than ring~1. The country of citizenship of foreign
residents exists in the census only as a municipal margin, but several
municipalities publish it by neighbourhood, zone or even census section
--- finer than ring~1. One ring, two directions, and in both cases the
attribute is attached at the resolution its source actually observes,
with that resolution declared.

\paragraph{Survey attributes: whole-vector donation.}
No aggregate source publishes attitudes or self-assessed health at
municipal level, so ring~2 attaches them by hot-deck donation from
public-use survey microdata: each synthetic individual receives the
\emph{complete} response vector --- \nAVQvars{} variables --- of one real
respondent drawn from the matching cell of region, sex, macro-age and
education, with a declared hierarchy of coarser cells as fallback where
a full cell is too thin. Copying the vector whole, rather than sampling
each variable independently, is the point: it preserves the empirical
correlation structure among the \nAVQvars{} variables at zero modelling
cost, because the joint was produced by a person rather than by an
assumption. 

The property is checkable, and Section~\ref{sec:measure}
reports the check.

Two properties of this ring must be stated because the release inherits
them. First, resolution: the public-use file supports conditioning down
to the region and no further, so the geography of attitudes stops at
the region while the geography of demography reaches the census section.
Second, reuse: the donor pool is regional and finite --- \poolER{}
respondents for one region of the fleet, \poolLomb{} for the other ---
so each vector serves tens of synthetic individuals, between
\donorReuseMin{} and \donorReuseMax{} times depending on municipal
population. Reuse is what makes the donation compatible with the release
regime (Section~\ref{sec:real}), and it is also the layer's binding
limit: virtually the whole pool is used at least once
(\donorCoverageMin--100\%), so donor diversity is saturated by
construction and cannot be improved by generating more individuals. The
effective number of distinct donors behind any subpopulation is
therefore a quantity a user must consult before reading attitudinal
statistics of small groups; it is computed per variable on its own
universe and shipped with the release diagnostics rather than left to
the reader's optimism.

\paragraph{Country of citizenship: a graded conditional.}
The census publishes, per municipality, the foreign population by
country and sex, and, per census section, the count of foreign residents
--- but not their composition. Left there, every section of a city would
receive the same national mixture, which is precisely wrong: the
composition of the foreign population is one of the most strongly
geographic attributes a city has. What varies across municipalities is
whether a local source exists to say so, and how finely. Ring~2
therefore places the attribute on a declared four-level scale
(Table~\ref{tab:tiers}): from the census margin alone, through
neighbourhood and zone tables published as municipal open data, to a
municipal register extract resolved at the census section.

\begin{table}[t]
\centering
\caption{Tiers are ordered by the information a source adds, which combines the 
fineness of its partition with the detail of its table: the tier~1 
municipality here has more units than the tier~2 one, and less to say about each.}
\label{tab:tiers}
\small
\begin{tabular}{@{}p{0.05\linewidth}p{0.24\linewidth}p{0.42\linewidth}p{0.17\linewidth}@{}}
\toprule
tier & geographic unit & what the source carries & example \\
\midrule
0 & --- & nothing local: the census margin only & Modena \\
1 & neighbourhood (33) & a few dozen countries, no sex, a residual
    class & Brescia \\
2 & statistical zone (19) & \bolognaCountries{} countries with sex, no
    residual & Bologna \\
3 & census section (\parmaSections) & one row per resident: country,
    sex, age & Parma \\
\bottomrule
\end{tabular}
\end{table}

The local sources are register extracts, of dates other than the
census, so the rule of ring~1 applies unchanged: their \emph{form} is
used, not their levels. The local table enters as the seed of a
two-margin fit whose margins are both censuary --- the municipal
distribution by country and sex, and the census count of foreign
residents in each geographic unit --- and, sharing a total by
construction, the system is always solvable: the fit converges in
\ipfIterMin--\ipfIterMax{} iterations to a residual of order
\ipfResidual. Imposing the local counts as well would make the margins
incompatible, and by a wide margin: the register of one municipality of
the fleet counts \bsRegisterForeign{} foreign residents where the census
counts \bsCensusForeign. 

Tier~0 is not a degraded path but the tested default: the country is
conditioned on sex alone, within the municipal census margin, and the
geography of foreign residents comes entirely from the section counts.
It was exercised end-to-end on Modena, whose portal
does publish citizenship by neighbourhood, but only as a binary ---
Italian or foreign. That gives the quantity of foreign residents, which
the census already provides per section; what a conditional needs is
which countries they come from, and that the source does not carry.

The first question is whether the tier machinery distorts anything when
it has nothing to work with. It does not: the tier~0 population differs
from the one produced with the conditional switched off entirely by a
total variation distance of \tierZeroTVD{} overall and
\tierZeroTVDzone{} by neighbourhood --- sampling noise. Where a local
source does exist, the same comparison at the same level moves the
composition by \geoTVDmin--\geoTVDmax{}, five to seven times more. The
machinery is inert where there is nothing to condition on, and
substantial where there is.

Movement, however, is not yet information: any relabelling of
individuals across neighbourhoods would move the composition somewhat.
The release therefore measures the higher tiers against a permutation
null --- the share of foreign residents whose country changes under the
geographic conditional, divided by the same share under two independent
permutations. Across the tier~1--3 municipalities the excess is
\excessBrescia--\excessBologna{} at the neighbourhood level: the
conditional carries between two and three times the information a
random relabelling would.

Two results follow. The first is that \emph{a poor but geographically
resolved source is worth about as much as a rich one}. A tier~1 table
of some nineteen countries, without sex and with a \bresciaResidual\%
residual, yields an excess of \excessBrescia{}; a tier~2 table of
\bolognaCountries{} countries with sex yields \excessBologna{}. What
matters is the partition, not the vocabulary --- an encouraging finding
for coverage, since a table of country by neighbourhood, even truncated
to the twenty largest nationalities, is something many Italian
municipalities already publish.

The second is a negative control. Measured at the \emph{section} level
rather than the neighbourhood, the tier~1 and tier~2 municipalities
show an excess of \excessSectionNull{} --- nothing at all, which is
correct, because their sources stop at the zone. Only the tier~3
municipality, resolved to \parmaSections{} sections, shows a real
excess below the neighbourhood (\excessSectionParma). The measure finds
geographic information exactly where the sources place it, and reports
none where they do not.

\paragraph{One door, one mechanism.}
The formulation is indifferent to the shape of the source. Bologna
supplies an aggregated table by zone, Parma a register extract with one
row per resident: two very different objects, handled by the same
two-margin fit, differing only in the geography that enters the second
margin. It is also indifferent to the attribute. What the scheme
requires of a municipality is a table of \emph{something} by a
sub-municipal unit; what it returns is that something conditioned at
that unit, with the census margins preserved and the tier declared.
Citizenship is where a suitable table happens to exist today across
several municipalities --- the municipal open-data door of
Section~\ref{sec:sources} is an extension point rather than a special
case (Section~\ref{sec:outlook}).

\subsection{Ring 3: placement --- section, age, address}

Ring~3 turns a demographic profile into a located one, by three
assignments that are three declared conditional assumptions: a census
section within the individual's zone, an exact year of age within the
age class, and a street address within the section. The three share a
form: the finer coordinate is drawn given the coarser one and given
whatever the sources cross with it --- the census crosses geography
with sex, broad age and citizenship; the register gives a single-year
age profile; the address register gives the civic numbers of each
section --- and is assumed independent of everything else. Stating them
separately is deliberate, because each can be contested on its own.

\emph{The section is an exact allocation, not a draw.} Section counts
from the census are honoured by construction: individuals are
apportioned to sections by largest remainder within the cells the
sources cross with geography, so the per-section error of the released
population is the residue of integer apportionment rather than of
sampling. The difference is large. Sections of the fleet hold
\sectionMeanMin--\sectionMeanMax{} residents on average, and the
synthetic population misses the census count of a section by
\maeSectionMin--\maeSectionMax{} persons --- about one person in a
hundred. Drawing the same individuals at random against the same
section probabilities would miss it by roughly \maeMultinomial{}
instead, nearly an order of magnitude worse, because each section would
then carry the noise of its own draw (Section~\ref{sec:measure}). This
is what makes section-level statistics of the release usable at all.
The assumption it rests on is that education, professional condition
and migratory background are independent of the section given the zone,
sex, broad age class and citizenship: the census crosses those with
geography, and the rest is declared to carry no sub-zone signal.

\emph{The exact age is drawn within the class.} The register supports a
single-year profile at municipal level, and the assumption is that the
same profile holds within the age classes of each section, with the
open top class resolved by a declared convention. The assumption has two
measured costs, reported rather than smoothed away. The model's age bins
do not coincide with the published five-year classes, so re-aggregating
the synthetic population to those classes leaves a small residual,
concentrated at one boundary. And since education is constrained at the
level of a coarse age class while the exact age arrives afterwards and
independently, a few per cent of individuals end up carrying a
qualification below its minimum attainment age
(Section~\ref{sec:measure}). Both follow from the order of assignment,
both are bounded, and both have declared repairs that do not require
regenerating the population.

\emph{The address is drawn uniformly among the civic numbers of the
section}, from the national address register: the address exists, the
assignment within the section is arbitrary, and the public release
regime withholds the address itself while keeping a coordinate
randomised inside the same section (Section~\ref{sec:real}). Coverage is
high --- above \addrFromSection\% of individuals receive an address from
their own section in every municipality of the fleet --- but it is worth
stating what coverage depends on: sections that are populated and carry
no georeferenced civic number fall back to the zone, and whether that
happens is a property of how a municipality has certified its addresses,
not of the pipeline. Individuals in institutional co-residence are
placed by their own convention, with no address and the zone centroid as
coordinate, and are identifiable as such (Section~\ref{sec:real}).

All three draws are deterministic under the release seed, like every
other draw in the pipeline --- the property that
Section~\ref{sec:measure} certifies as byte-level reproducibility.

\subsection{Ring 4: households under the census size distribution}

Ring~4 assembles individuals into households. The binding constraint is
the census: the permanent census publishes, per section, the
distribution of households by size, and the assembly honours it section
by section, resolving the open top class and the accounting residue
explicitly. What the census does not publish is composition --- who
lives with whom --- and here the architecture repeats the honesty of
ring~1: household configurations are drawn from a repertoire built on
survey microdata, conditioned on the demography already generated, and
\emph{declared as model}, since no census reference exists for
household typology at this level. Individuals whom the section's
accounting cannot place in ordinary households --- a residue too large
to be top-class truncation --- are identified as institutional
population (care homes, student residences, barracks) and carry an
empty household identifier: \convivenzaMin--\convivenzaMax\% of
individuals across municipalities, identifiable rather than silently
absorbed.

The household layer ships as a separate file joined to the population by
individual identifier. The separation is deliberate: deriving the family
role downstream leaves the ring-1 state space untouched --- no refit, no
new structural zeros --- and lets the household layer version
independently of the population it annotates.

\section{What, in a record, is actually real}\label{sec:real}

A released record looks like a person: a name, an age, an address, a
household, opinions. Before any measurement, the reader is owed a
precise statement of what in that record is real --- and the answer is
not uniform. Table~\ref{tab:provenance} gives it component by
component.

\begin{table}[t]
\centering
\caption{Provenance of the components of a released record.}
\label{tab:provenance}
\small
\begin{tabular}{@{}p{0.26\linewidth}p{0.32\linewidth}p{0.30\linewidth}@{}}
\toprule
component & provenance & what is real \\
\midrule
demographic attributes (sex, age class, marital status, citizenship,
education, condition, migratory background, parents' origin, zone) &
drawn from a maximum-entropy distribution under census constraints &
the \emph{aggregates} are real; the individual is a sample of a
distribution, and no record corresponds to anyone \\[2pt]
attitudes and health (\nAVQvars{} survey variables) &
the complete response vector of one real survey respondent, copied
whole &
the vector is real --- already protected at source by the statistical
office's public-use release, and reused across tens of synthetic
individuals, so no combination is unique to one record \\[2pt]
census section, exact age, address &
allocated within the census section; the address uniformly among its
registered civic numbers &
the \emph{counts} per section are real; the assignment carries no
information about anyone \\[2pt]
household id and role &
assembled under the census size distribution per section; composition
from a survey-based repertoire &
the size distribution is real per section; the household is a model \\[2pt]
names, detailed titles, sector, biography &
deterministic rendering from registered repertoires and
census-conditioned structure &
nothing: plausible by construction, and therefore collident --- a name
individuates no one \\
\bottomrule
\end{tabular}
\end{table}

Two rows need a word. The second is the one place where real
individual data enter the release, and they enter already protected:
the attitudinal variables are whole response vectors of public-use
survey respondents, a file class the statistical office produces by
subsampling and disclosure treatment precisely so that it can
circulate without conditions, and each vector is donated to tens of
synthetic individuals, so no combination is unique to a record. The
last is rendering: names, titles and biographies are deterministic
functions of what the model has already generated, adding plausibility
and nothing else.

The distinction underneath the table is the one that matters legally.
These populations are not anonymised data. Anonymisation starts from
real individual records and must demonstrate that the link to the
person has been broken, with re-identification as the residual risk;
simulation from aggregates starts from tables of counts, there never
was a link, and there is no one to re-identify. No component of a
released record is personal data.

The public release regime is nonetheless conservative, and enforced in
the data rather than in a terms-of-use clause: released files carry no
names and no street addresses, and every individual's coordinate is
randomised within its census section (median displacement
\coordMedianDispl~m, \coordWithinSection{} of points remaining within
their section), so that section-level statistics are preserved exactly
while nothing finer can be read from a point.

\section{Measurements at the release tag}\label{sec:measure}

Each ring of Section~\ref{sec:rings} makes a guarantee, and this section
is the ledger that tests them: for each guarantee, one number, measured
at the release tag against a declared comparison --- a census table, a
null model, a sampling floor. Where a diagnostic revealed a limit, the
limit is reported with its mechanism rather than absorbed. The release
has two layers and they answer different questions, so the ledger is in
two parts: \nReference{} reference municipalities, articulated into
sub-municipal zones and measured in full detail
(Section~\ref{sec:measure:ref}), and the \nFleet{} municipalities of the
regional fleet, which carry no sub-municipal articulation and are
reported in aggregate (Section~\ref{sec:measure:fleet}).

\emph{Reproducibility.} Regenerating the entire release from the tagged
commit reproduces every file byte for byte on a single desktop
workstation (\workstation). Determinism is not a side effect but a
design constraint: every draw in the pipeline is seeded, and the two
files per municipality that embed a generation timestamp are compared
modulo that field. The claim is verified against the \emph{published}
bundle, not a working copy: what is reproduced is what anyone can
download. The seed is a parameter rather than a constant, so the same
command reproduces this population or draws another from the same
fitted distributions --- a distinction that matters for simulation,
where a single population is one realisation and a study may want
several. The pipeline itself was developed with AI assistance; what the
release certifies is not how the code was written but that it runs, and
that its output is reproducible from the tagged commit by anyone.

\emph{The demographic base: register and census agree exactly.} The
spine of ring~1 comes from the population register; the conditional
structure comes from the permanent census. Before trusting the
form-not-levels construction, the two sources were compared directly, at
the level of decoded source tables, before any processing: sex by single
year of age, register at 1~January against census at 31~December of the
preceding day, \spineCells{} cells over \spineMunicipalities{}
municipalities --- \spineDiscrepant{} discrepant cells, with a maximum
absolute difference of zero. The identity is no coincidence: under the
permanent census both dissemination products are projections of the same
statistical register of individuals \citep{istat2026nota}, so the spine
and the conditional layer are two views of one underlying accounting ---
which is precisely what makes treating one as hard and the other as form
consistent rather than convenient.

\subsection{Three errors, and which one answers which question}
\label{sec:measure:errors}

The acronym MRE has so far been used for three different quantities,
and the difference between them is what every diagnostic below turns
on. For a constrained cell~$c$ with positive target~$t_c$, the fitted
distribution assigns an expected count~$e_c$ and the drawn population
contains~$n_c$ individuals; each of the three compares a different pair.

The \emph{fit residual}, $|e_c-t_c|/t_c$ averaged over positive-target
cells, answers whether the model reproduces the margins. It is the
solver's own error and it is small by construction: the dual converges
to tolerance \fitTol{}, and what remains --- \mreAlphaPos{} across the
release --- is not solver imprecision but the reconciliation of census
tables that do not close on each other to the individual. It measures
the sources, not the population.

The \emph{sampling error}, $|n_c-t_c|/t_c$ averaged the same way,
answers how far the drawn population is from the tables --- which is
what a user actually meets --- and it is two orders of magnitude larger,
\sampleMREmin--\sampleMREmax\%, for a reason unrelated to the fit: a
count of expectation~$e_c$ fluctuates by~$\sqrt{e_c}$, so drawing $N$
individuals from an \emph{exactly} fitted distribution already produces
an error of this size.

The \emph{floor} answers how far it \emph{should} be: the sampling
error that a perfectly fitted distribution would still show, computed
cell by cell from the constraint set. It is the only honest comparison
for the sampling error, and the two are read side by side and never in
isolation --- an observed error at its floor has nothing left to
explain.

The floor is a mean of ratios, and a ratio diverges as its denominator
goes to zero, so a single constrained cell with a very small positive
target dominates the average --- which is why one municipality of the
fleet shows a floor of three thousand per cent, and why a fourth,
scale-free quantity is the one to consult where expectations are small.
That is $z_c=(n_c-e_c)/\sqrt{e_c}$, whose mean absolute value has
expectation $\sqrt{2/\pi}\approx\meanZtheory{}$ under independent
draws --- the expected absolute value of a standard normal --- and
whose extreme values in Table~\ref{tab:quality} are reported together
with the expectation of the cell that produces them. The
pattern is unambiguous: every $|z|$ above ten sits on a cell expecting
one individual, while the municipality whose worst cell expects five
thousand reads $|z|_{\max}$ just above three. Relative error is the
wrong summary at small expectations; nothing about those
municipalities' populations is anomalous.

\subsection{The reference municipalities}\label{sec:measure:ref}

\emph{Ring 1: the draw, not the fit.} Table~\ref{tab:quality} reports
fit and placement diagnostics for the \nReference{} municipalities that
carry sub-municipal articulation. Observed sampling error is at or below
its floor in most of them and never far above it, and the mean $|z|$
stays in \meanZmin--\meanZmax{} against a theoretical
\meanZtheory{} --- so the drawn populations behave, to first order, as
independent samples from their fitted distributions. No declared hard
zero is violated in any municipality, and the impossible demographic
combinations excluded by construction (\nExclusionsRef{} of them,
depending on which cells the local constraint set resolves) were
re-verified at population level, with zero occurrences.

\emph{Where the residuals are not independent, and why.} The dispersion
of the standardised errors is not unity: it runs
\sdZmin--\sdZmax{} across the reference municipalities, and it grows
with the number of constrained cells --- \sdZcellsMin{} cells give
$\mathrm{sd}(z)=1.00$, \sdZcellsMax{} give $1.39$. This is a property of
the constraint set, not of the sampling: the cells are overlapping
margins of the same joint distribution, so their residuals are
mechanically correlated, and the denser the template the stronger the
correlation. Under such dependence the variance of $z$ exceeds unity
while its mean absolute value does not, which is what the two columns
show. The practical consequence is bounded and worth stating: tail
quantiles of $z$ should not be read against a normal reference, and the
share of cells beyond $|z|>3$ (\zThreeMin--\zThreeMax\%, against
\zThreeAtt\% expected) is the quantity to consult instead.

\begin{table*}[t]
\centering
\caption{Per-municipality diagnostics for the \nReference{} reference
municipalities at tag \texttt{\releaseTag}. \emph{Fit}: constrained
cells with positive target; sampling MRE and the floor it must be read
against (Section~\ref{sec:measure:errors}); mean and standard deviation
of the per-cell standardised error, whose mean equals
$\sqrt{2/\pi}\approx\meanZtheory{}$ under independent draws; and the
largest $|z|$ with, in brackets, the expected count of the cell
producing it. \emph{Placement}: mean absolute error of section
populations (exact allocation; multinomial baseline
$\approx$\maeMultinomial) and mean absolute five-year seam residual per
section. Absolute per-section columns scale with mean section size and
compare within a row, not across municipalities.}
\label{tab:quality}
\scriptsize
\setlength{\tabcolsep}{3pt}
\begin{tabular}{@{}lrrrrrrrr@{}}
\toprule
municipality & cells & MRE & floor & mean $|z|$ & sd$(z)$ & max $|z|$ & alloc.\ MAE & seam \\
 & ($\alpha>0$) & (\%) & (\%) & & & (at $e_c$) & (per sect.) & (per sect.) \\
\midrule
Bologna              & 1\,751 & 7.05 & 5.29 & 0.84 & 1.391 & 36.0 (1) & 1.36 & 5.11 \\
Brescia              & 2\,949 & 7.82 & 9.52 & 0.80 & 1.012 & 7.1 (2) & 1.57 & 5.34 \\
Parma                & 1\,349 & 4.99 & 6.10 & 0.80 & 1.014 & 3.7 (9) & 1.44 & 5.74 \\
Modena               & 629 & 3.95 & 5.07 & 0.82 & 1.018 & 3.1 (5577) & 0.74 & 2.61 \\
Reggio nell'Emilia   & 629 & 4.74 & 5.32 & 0.78 & 0.979 & 3.8 (27) & 0.90 & 3.32 \\
Ravenna              & 1\,108 & 7.99 & 7.50 & 0.85 & 1.164 & 17.0 (1) & 0.74 & 2.27 \\
Rimini               & 789 & 4.55 & 5.41 & 0.82 & 1.014 & 3.3 (13) & 0.89 & 2.57 \\
Ferrara              & 261 & 9.33 & 7.95 & 0.80 & 1.098 & 7.1 (2) & 0.72 & 2.41 \\
Forl\`i              & 1\,989 & 11.04 & 3\,189 & 0.85 & 1.092 & 10.0 (1) & 1.18 & 4.08 \\
Cesena               & 1\,267 & 8.19 & 10.12 & 0.80 & 0.996 & 3.2 (7) & 1.05 & 3.02 \\
Piacenza             & 629 & 5.48 & 6.70 & 0.91 & 1.118 & 4.1 (166) & 1.07 & 3.93 \\
Castenaso            & 257 & 15.81 & 23.68 & 0.80 & 1.000 & 2.9 (170) & 0.87 & 3.21 \\
\bottomrule
\end{tabular}
\end{table*}

\emph{The fit is at its floor block by block, not only on average.} A
mean over all constrained cells can hide a block that is systematically
off, so Table~\ref{tab:blocks} opens the constraint set of one
municipality --- \blockMunicipality{}, \blockZones{} zones,
\blockCount{} blocks --- and compares observed against floor within
each. Two things are visible there that the aggregate cannot show.
Sampling error varies by more than an order of magnitude across blocks,
from well under one per cent on the two-way age blocks to above twenty
on the three-way block resolving parents' origin --- and it tracks the
floor throughout, because both are governed by the same thing, the
expected count per cell. The finest block of all, resolving
\blockFinest{} cells of zone by sex by age by citizenship, reads
11.9\% against a floor of 14.6\%: the error is largest exactly where
the constraint set is most demanding, and still below what an exactly
fitted model would produce. No block sits materially above its floor.

\begin{table*}[t]
\centering
\caption{The constraint set of \blockMunicipality{} opened block by
block: observed sampling error against its floor, with the mean
standardised error and the count of cells beyond $|z|>3$. Error scales
with the fineness of the block and tracks the floor throughout.}
\label{tab:blocks}
\footnotesize
\begin{tabular}{lrrrrr}
\toprule
constraint block & cells & MRE & floor & mean $|z|$ & $|z|>3$ \\
 & & (\%) & (\%) & & \\
\midrule
sex $\times$ background                       &   12 &   2.14 &   2.81 & 1.03 & 1 \\
age $\times$ education                        &    9 &   0.31 &   1.27 & 0.24 & 0 \\
age $\times$ activity                         &   20 &   0.26 &   1.31 & 0.20 & 0 \\
citizenship $\times$ education                &   12 &   1.82 &   1.98 & 0.82 & 0 \\
citizenship $\times$ activity                 &   14 &   2.56 &   2.34 & 1.13 & 0 \\
citizenship $\times$ background               &   12 &   1.39 &   1.95 & 1.23 & 0 \\
zone $\times$ sex $\times$ age                &  192 &   4.13 &   5.38 & 0.78 & 0 \\
zone $\times$ sex $\times$ education          &  144 &   4.41 &   5.14 & 0.82 & 0 \\
zone $\times$ sex $\times$ background         &  144 &   9.65 &  12.15 & 0.84 & 2 \\
sex $\times$ age $\times$ marital status      &   52 &   9.40 &   8.79 & 0.80 & 0 \\
sex $\times$ age $\times$ citizenship         &   32 &   3.33 &   3.47 & 0.78 & 0 \\
sex $\times$ age $\times$ education           &   78 &   3.88 &   5.31 & 0.69 & 0 \\
sex $\times$ age $\times$ activity            &   72 &  13.10 &  19.04 & 0.70 & 0 \\
sex $\times$ background $\times$ parents' origin &   29 &  22.09 &  21.91 & 0.99 & 1 \\
zone $\times$ sex $\times$ age $\times$ citizenship &  384 &  11.87 &  14.56 & 0.80 & 0 \\
zone $\times$ sex $\times$ age $\times$ activity &   96 &   4.72 &   6.67 & 0.75 & 0 \\
\bottomrule
\end{tabular}
\end{table*}

\emph{Ring 2: what the donation preserves, and what it costs.} Copying
whole response vectors is meant to preserve the joint structure of the
survey, and it does: across the pairs the attitudinal variables admit,
the correlations of the synthetic population match those of the donor
pool, and the donors' own pattern of missingness is transmitted intact
--- coverage in the population tracks coverage in the pool to within
\avqCoverageGap\% on every variable. The cost is reuse, and it scales
with municipal population: each donor serves
\donorReuseMin--\donorReuseMax{} synthetic individuals across the
release, and in the largest municipalities virtually the whole regional
pool is drawn at least once (\donorCoverageMin--100\%). Donor diversity
is therefore saturated by construction in the large cases, and the one
municipality drawing on a different regional pool carries proportionally
more distinct donors at equal population, as the design predicts. The
effective number of donors behind any subpopulation is computed per
variable battery on its own universe and ships with the release --- the
quantity to consult before reading attitudinal statistics of small
groups, and one that differs from the nominal sample size by a factor
of five to twenty.

\emph{Ring 4: the friction of the household constraint.} The census
size distribution per section is honoured, its open top class resolved
by a declared convention. On the reference municipality the household
total matches the census to the digit and the size distribution
deviates by less than \pfDistribMaxDev\% in every class; of
\pfTotalSections{} sections, \pfExactSections{} close exactly. The
remainder need an adjustment, and which adjustment is itself
informative: the census may overstate a section relative to its
population, the open class may need truncating, or the section may hold
people who cannot be placed in ordinary households at all. The last
case is how the institutional population is identified ---
\convivenzaMin--\convivenzaMax\% of individuals across the fleet, who
carry an empty household identifier rather than being silently absorbed
into families.

\subsection{The regional fleet}\label{sec:measure:fleet}

The \nFleet{} municipalities generated in the second campaign carry no
sub-municipal articulation --- their census sections are the finest
spatial unit and there is no zone layer above them --- so what is
reported here is not a per-municipality ledger but the distribution of
the same diagnostics across a region. Together with the reference
cases they cover \nMunicipalitiesER{} of the
\nRegionMunicipalities{} municipalities of Emilia-Romagna
(\coverageMunicipalities\%), and \popTotal{} individuals.

\emph{What holds across all of them.} The structural exclusions ---
demographic combinations declared impossible and removed from the state
space before fitting --- carry \exclusionMassAll{} probability mass in
\emph{every} municipality of the fleet, which turns a property
previously verified on a single case into one verified on \nFleet{}.
The generated total matches the census population exactly in every
municipality. The fit residual stays within
\fitResidualFleetMin--\fitResidualFleetMax{} with a median of
\fitResidualFleetMed{}, showing no trend with population: the solver
does not degrade as the state space grows, which is the property that
makes the fleet possible at all.

\emph{The admission threshold, verified after the fact.} Municipalities
were admitted above \fleetThreshold{} inhabitants, and the reason is a
ratio the release makes measurable: individuals per state of the fitted
model. Below one, a municipality is a sample smaller than its own
model, and no amount of exact fitting can make its finest cells
meaningful. Table~\ref{tab:bands} reports the median of that ratio and
of three quality diagnostics by population band. The ratio rises
monotonically from \indPerStateBands{}, and the relative placement error
falls as it does; donor reuse rises, as the design predicts. The
threshold sits at the right place with a narrow margin --- at 2\,500 the
lowest band would have fallen below one --- and the case that confirms
it is a municipality excluded after generation:
\excludedMunicipality{}, admitted on a register population above the
threshold but whose census population of \excludedPop{} gives a ratio of
\excludedRatio{}. It is the same municipality that the source
reconciliation had already flagged as the region's largest register
--census discrepancy. Two independent criteria, one municipality at the
boundary: its files remain on disk and out of the release.

\begin{table*}[t]
\centering
\caption{The regional fleet by population band: medians of individuals
per model state, of the fit residual, of donor reuse, and of the
section-level placement error relative to mean section size. The first
column is the admission criterion, verified after generation on
\nFleet{} municipalities rather than assumed.}
\label{tab:bands}
\footnotesize
\begin{tabular}{lrrrrr}
\toprule
population band & municipalities & ind./state & fit residual & donor reuse & rel.\ MAE \\
 & & & ($\times10^{-4}$) & ($\times$) & (\%) \\
\midrule
3\,000--5\,000    &  51 &  1.30 & 4.9 &  1.6 & 1.0 \\
5\,000--10\,000   &  93 &  2.27 & 4.7 &  2.1 & 0.7 \\
10\,000--20\,000  &  65 &  4.21 & 5.0 &  3.1 & 0.6 \\
20\,000--50\,000  &  22 &  8.64 & 4.6 &  6.1 & 0.5 \\
above 50\,000     &   2 & 20.12 & 5.0 & 14.3 & 1.0 \\
\bottomrule
\end{tabular}
\end{table*}

\emph{Placement without articulation.} Section populations are
reproduced with a mean absolute error of
\maeSectionMin--\maeSectionMax{} individuals across the release, on
sections averaging \sectionMeanMin--\sectionMeanMax{} residents; in
relative terms the error is \maeSectionRelMin--\maeSectionRelMax\% of
section size, with a median of \maeSectionRelMed\%, and the correlation
between observed and synthetic section totals does not fall below
\corrSectionMin{} in any municipality. The foreign-resident count per
section, which is the constraint most exposed to small numbers, is
reproduced at a correlation above \corrStrMin{} throughout. These are
the quantities a user of the fleet should consult: what the fleet
guarantees is the section, not the neighbourhood, because the fleet
municipalities have no neighbourhood.

\section{The Animarium viewer and the release regimes}\label{sec:viewer}

A data release that can only be downloaded is, in practice, released
only to those who already know what to ask of it. Animarium
(\url{https://animarium.it}) is the release's inspection instrument: a
viewer in which any reader can open a municipality, filter its
population, and see every statistic next to the number it should be
compared with. We regard it as part of the release, not an accessory:
several of the limits declared in Sections~\ref{sec:rings}
and~\ref{sec:measure} were surfaced, and are kept honest, by the
instrument that displays them. The interface is available in Italian and English

\emph{What the viewer is technically.} A single hand-written HTML page:
no framework, no build step, no server-side component. The page loads
an embedded analytical database compiled to WebAssembly, reads the
released Parquet files directly over HTTP range requests --- fetching
only the byte ranges a query touches, so that opening a municipality
does not mean downloading it --- and draws its bars, maps and export
graphics itself.

The choice is deliberate and load-bearing: a static page served from a
folder is the most reproducible artefact a viewer can be, anyone can
serve it locally from the open bundle with no installation, and the
absence of a dependency graph means that what is served is the released
files themselves, byte for byte, rather than a rendering of them.
 The one external dependency is opt-in: the
cartographic base layer is off by default, the panel drawing its
choropleths on an empty background, and a reader who switches a tile
provider on is told it is an external service.

\emph{Every number carries its comparison.} The panel is organised
around one idea. Filters are the bars themselves: clicking a bar
filters the population, active filters become removable pills, and
every marginal on screen then shows up to three markers with three
distinct meanings. The \emph{bar} is the
filtered subpopulation. The \emph{tick} is the whole city: the gap
between bar and tick measures the association between the filter and
the displayed attribute. The \emph{diamond} is the census count at the
filter's level: the gap between bar and diamond measures model error,
in the only place where model error is defined --- where a block of the
constraint set contains the filter's attributes together with the
displayed one. That condition holds for \diamondPairsKNC{} of
\pairsKNC{} attribute pairs in the articulated configuration and
\diamondPairsKSC{} of \pairsKSC{} in the unarticulated one --- a
property of the constraint template, identical for every municipality
--- and where the diamond cannot exist the panel says so instead of
hiding it. The boundary of Section~\ref{sec:rings} between what is
census-backed and what is maximum-entropy extrapolation is thereby not
a paragraph in this paper but a visible property of every view: the
reader who filters by an attribute pair the census never crosses sees,
explicitly, that the comparison is not available.

\emph{Views are citable.} The entire state of the panel ---
municipality, filters, open views, map mode --- lives in the URL query
string. A view can therefore be sent in one line, and cited in a
paper: the recommended citation of a view is the URL together with the
SHA-256 prefix of the municipality's Parquet file, whose per-file
hashes are published with the release. A figure built from the viewer
carries, in its caption, the very address that reproduces it, and the
fingerprint says which data that address showed --- so the citation
survives redeployment, and detects both tampering and the ordinary
case of a file that has since been regenerated.

We give addresses rather than screenshots throughout: a reader can open
a view and interrogate the population that produced it, which no
reproduction of the interface would allow.

\emph{Deposit and service are different objects.} What this paper
measures is the deposited release: a tagged commit and an archived
dataset with a persistent identifier, from which every released file
is reproduced byte for byte (Section~\ref{sec:measure}). The site is a
living service and is meant to grow --- further municipalities and
regions will appear there before any deposit --- and the two are kept
honest by keeping them apart: an archive that never changes, a service
that always can, with the file fingerprints as the bridge. A citable
address on a growing service requires a commitment, and we state it:
municipality identifiers and the state parameters in the query string
are a public interface, later versions read the state written by this
one, and an address that cannot be honoured is reported rather than
silently resolved to something else. That holds for as long as the
service is maintained --- a weaker guarantee than the deposit's,
deliberately: the address is a convenience, the deposit is the
guarantee, and a citation naming both survives the failure of either.

\emph{What serving it requires.} Static files over HTTPS with range
requests and no file-size ceiling: any host meets it, including a
laptop, and the deployed folder carries a self-test for range support
because that requirement fails silently. The domain is registered
independently of the host, so the addresses cited here survive a change
of platform; switching the site off would not withdraw what has been
downloaded.

\emph{Release regimes.} The viewer serves the public regime of
Section~\ref{sec:real}, enforced in the files it reads; the narrative
layer and the export with exact addresses are separate regimes that
never enter the public bundle. The viewer cannot leak what the bundle
does not contain.

\section{Possibilities and outlook}\label{sec:outlook}

The release covers one region above a population threshold, and the
first thing to say about it is what it is not: a sample of
municipalities chosen for their convenience. Above the threshold it is
the region, exhaustively --- of \nRegionMunicipalities{} municipalities,
\nMunicipalitiesER{} lie above \fleetThreshold{} inhabitants and hold
\fleetPopShare{} of the population --- so the question this kind of work
usually has to answer, why these places and not others, is replaced by
one the registry answers: which municipalities fall below the
threshold, and why. Below it the sampling floor of
Section~\ref{sec:measure} dominates the constrained cells, a
municipality becomes a sample smaller than its own model
(Section~\ref{sec:measure:fleet}), and a synthetic population adds
little to the published tables. Brescia, in Lombardy, is the one municipality outside the region: it
is included because its open data provided the first tier~1
conditional of Section~\ref{sec:rings}, and it remains the tier's
reference case. What makes the collection extensible is that
two of the three doors are national: census and register tables arrive
through a dissemination API, and census-section counts and the address
register are published for the whole country, so the inputs of
rings~1 and~3 are available for any Italian municipality without
negotiation. Only the survey microdata require a request, made once and
valid for all municipalities, and only the sub-municipal conditional
depends on what an individual administration chooses to publish. That
the architecture travels is not a promise but something the release
already exercises: the city outside the region draws on a different
regional survey pool --- \poolLomb{} respondents against \poolER{} ---
through the same code path, with a registry entry instead of a code
change, and its diagnostics fall in the same bands as the rest
(Table~\ref{tab:quality}). A second region is in production at the time
of writing; what a new region costs is the acquisition of its published
tables, not a change to the method.
 
The same door admits more than it currently carries. Household income
is the most consequential absence, and the route to it is charted in
two steps. The first is a coherent assignment of economic sector and
professional position to each employed individual: the constraint set
already carries both as municipal margins (C9 and C10 in
Table~\ref{tab:constraints}), but not yet as attributes consistent
within a person and a household, and that is work in progress not
reported here. The second is income itself, conditioned on those
attributes: survey microdata supply the variable at regional
resolution, and the tax authority publishes income class frequencies
per municipality --- exactly the pairing that \citet{scarpa2026} show
to be decisive, since an attribute not carried by the constraints is
reproduced poorly and becomes accurate as soon as a benchmark carries
it. In the architecture of Section~\ref{sec:rings} that is a ring~2
attribute with a municipal margin, not a new method. The statistical
office has meanwhile extended its section-level release with country
of birth, dwellings and household car ownership, each of which enters
as a new block of the constraint set or as a new conditional. And
nothing in the tier scheme is specific to citizenship: it requires a
table of some attribute by some sub-municipal unit, so any variable an
administration publishes at that resolution can be conditioned on it,
with the tier declared as it is for the country.
 
What the release supports, in the end, are decisions taken below the
level at which official statistics are published. Institutional risk
communication is the case that motivated the work: the residents of the
neighbourhoods around a contaminated site are not a homogeneous public,
and a campaign designed for the municipal average reaches a composition
that does not exist anywhere in particular. The same holds for the
siting of a local service, for estimating who is within walking distance
of one, and for the ex-ante assessment of a measure whose incidence
depends on household composition rather than on individual attributes.
In each case the synthetic population is not the analysis but its
substrate: it supplies individuals where the sources supply only counts,
and it declares, attribute by attribute, how much of what it supplies is
observed.
 
Simulation is the second use, and the one this paper deliberately does
not evaluate. Released records carry a deterministic narrative rendering
that makes them usable as personas for language-model agents, and work
on that layer is under way; what such simulations validly show, and what
would have to be measured before believing them, is the subject of
companion work \citep{degliesposti2026sive,larooij2025}. The claim made
here is narrower and prior to it: whatever an agent population is asked
to demonstrate, it should begin from individuals whose statistical
provenance is known.

Beyond attributes lies the direction we regard as the natural
continuation of this work, and it returns to where
Section~\ref{sec:intro} began. A synthetic individual currently has a
place but no knowledge of it: the record states a section, an address
and a coordinate, and says nothing about what is around them --- which
streets, which services within reach, what the neighbourhood looks like
from the doorstep. Urban digital twins describe exactly that, and are
being asked, from within their own literature, to find a way of
representing the people who live in them \citep{russo2026}. Coupling the
two would give each individual a local knowledge consistent with where
they live, derived from the geometry rather than assumed: residents who
move through a street network that exists, see a built environment that
is measured, and respond to interventions in it. The step is from a
population that is \emph{located} to one that is \emph{situated}, and it
is what would make these individuals usable as agents in an urban model
rather than only as respondents to a questionnaire. None of it is done;
the release is the part that had to come first.

We have described an openly released set of synthetic populations for
\nMunicipalities{} Italian municipalities --- an entire region above
\fleetThreshold{} inhabitants, \fleetPopShare{} of its residents ---
generated from published aggregates alone: no donor sample, no
restricted microdata, no input that a reader cannot obtain, and
therefore no released component that derives from an identifiable
person. Individuals occupy a census section, a year of age and an
address; households satisfy the census size distribution section by
section; each attribute is attached at the resolution of the source
that determines it, and that resolution is declared. All \nSources{}
sources are certified in an executable registry, and the whole release
regenerates from a tagged commit, byte for byte.

What the release claims, it measures. Every figure in this paper is
taken at that tag against a declared comparison --- a census table, a
null model, a sampling floor --- and where the comparison shows a
limit, the limit is reported with its mechanism rather than absorbed.
The reader is not asked to trust the pipeline but to run it, and not
asked to trust the numbers but to open the address beneath them.

There is an older discipline behind the choice of method. Given
macroscopic constraints and nothing else, take the distribution that
assumes nothing further and sample the microstates it allows: official
statistics publish the constraints, and a population is one of the
microstates compatible with them.
 
\section*{Data and code availability}

The populations described here are released as an open dataset under
CC-BY-4.0 archived with a persistent identifier (\doiDataset) at the tag release-v2.0;
 \doiConcept{} resolves to the latest version, and further attribute layers will be deposited as new versions of that record. 
 The archive is the citable object: individual
municipality files can also be downloaded from the viewer, but the
dataset as a whole is distributed only from the archive. The release is
frozen: its files will not be regenerated except to correct an error,
and further attribute layers, when they come, will be deposited as new
versions of the same record --- joined to the population by individual
identifier, as the household layer already is --- leaving every file of
this version unchanged.

Two software repositories produce and present it, both released under
the MIT licence and archived at the same tag: the generation pipeline
(\doiPipeline) and the viewer (\doiViewer); the data files and the
generated bundles are under CC-BY-4.0 and inherit the attribution
requirements of their sources. Regenerating the release requires the
pipeline at that tag and the sources listed in its registry, all
retrievable as described in Section~\ref{sec:sources} except the survey
microdata, which require a one-off request to the statistical office.
The composition of the release is itself declared in the pipeline: a
registry records each municipality with the state that admits it, and
the deposit is the set of municipalities that registry admits. It
contains, for every one of them, the per-municipality report the
pipeline writes, and \texttt{SHA256SUMS.txt}, the fingerprint of every
released file --- the verification path for the reproducibility claim of
Section~\ref{sec:measure}.

The viewer is served at \url{https://animarium.it}, and the addresses
cited in this paper resolve there under the commitment stated in
Section~\ref{sec:viewer}. The site is a service and will grow beyond
the release described here; what is fixed is the archive.

The technical report documenting the system and its first twelve
municipalities in full is available as \arxivReport.

\section*{Declaration of generative AI and AI-assisted technologies in the
manuscript preparation process}
 
During the preparation of this work the author used Claude (Anthropic)
to draft and revise passages of the manuscript, to assist with the
literature search, and to check quantitative statements in the text
against the project's own logs and source documents. After using this
tool, the author reviewed and edited the content as needed and takes
full responsibility for the content of the published article. Every
reference was verified against the original source, and every
quantitative claim in this paper is produced by the deposited code and
was checked against its output.
\bibliographystyle{elsarticle-harv}
\bibliography{references}
\end{document}